\documentclass[11pt]{article}
\usepackage{amsmath,amssymb,color,graphics,epsfig,cite,comment}
\newif\ifshowchanges
\showchangestrue
\ifshowchanges
  \definecolor{revision}{rgb}{0.83,0,0}
\else
  \definecolor{revision}{rgb}{0,0,0}
\fi

\usepackage{amsfonts}

\newcommand{\be}{\begin{equation}}
\newcommand{\ee}{\end{equation}}
\newcommand{\bea}{\setlength\arraycolsep{2pt} \begin{eqnarray}}
\newcommand{\controw}{\cr\noalign{\penalty10000}}
\newcommand{\eea}{\end{eqnarray}}

\def\0{{\sst{(0)}}}
\def\1{{\sst{(1)}}}
\def\2{{\sst{(2)}}}
\def\3{{\sst{(3)}}}
\def\4{{\sst{(4)}}}
\def\5{{\sst{(5)}}}
\def\6{{\sst{(6)}}}
\def\7{{\sst{(7)}}}
\def\8{{\sst{(8)}}}
\def\sst#1{{\scriptscriptstyle #1}}

\begin{document}
\raggedbottom
\clubpenalty=9000
\widowpenalty=9000

\begin{center}
{\Large\bfseries Doubly Rotating Dyonic Black Strings\\ in the Salam-Sezgin Model}\par
\vspace{30pt}

L. Ma, H. L\"u and Y. Pang

{\it Center for Joint Quantum Studies, Department of Physics,\\
School of Science, Tianjin University, Tianjin 300350, China }

\vspace{40pt}

\textbf{Abstract}
\end{center}

We construct non-extremal dyonic black strings with two independent
angular momenta in the six-dimensional Salam-Sezgin model. For
nonvanishing dipole charge, unequal rotations induce an electric component
of the Maxwell field even when the electric string charge vanishes.
We obtain the thermodynamic quantities and show that the product of the
outer and inner horizon entropies is independent of the mass.
In terms of the natural variables associated with the two horizons,
\(J_a-J_b\) and \(J_a+J_b\) enter the two first laws separately.
In the supersymmetric limit considered here, \(J_a=-J_b\) and only the
left sector contributes to the entropy. The limiting solution preserves
one quarter of the supersymmetry, which is enhanced locally to one
half on the horizon. By keeping the momentum boost finite, we obtain a different limit in
which the geometry is locally the direct product of a non-extremal BTZ
black hole and a squashed three-sphere. The Cardy formula reproduces
the two contributions to the entropy separately.

\vfill {\footnotesize liangma@tju.edu.cn \ \ \ mrhonglu@gmail.com \ \ \ pangyi1@tju.edu.cn }

\thispagestyle{empty}
\newpage
\tableofcontents

\newpage

\section{Introduction}

In six dimensions a black string can in general carry two independent
angular momenta associated with rotations in the two orthogonal planes
transverse to the string. However, in the Salam-Sezgin model~\cite{Salam:1984cj},
the magnetic dipole charge already squashes the transverse three-sphere
in the static solution. In the rotating dyonic string solution
of \cite{Ma:2023rdq}, the two angular momenta were taken to be
equal so that the rotation was along the \(U(1)\) fibre of the already squashed
three-sphere, preserving the isometry of the \(S^2\) base. The question
was left open as to whether the two angular momenta could be varied
independently for a squashed three-sphere. In this paper we show that this is indeed possible.

The Salam-Sezgin model is a six-dimensional \(\mathcal N=(1,0)\)
supergravity coupled to a tensor multiplet and a vector multiplet
gauging the \(U(1)_R\) symmetry. The bosonic Lagrangian is given by
\bea
\mathcal{L}&=&R-\frac{1}{4}(\partial\varphi)^2-\frac{1}{12}e^\varphi H^2-\frac{1}{4}e^{\frac{1}{2}\varphi}F^2-8g^2e^{-\frac{1}{2}\varphi}\,,\controw
F_{\2}&=&dA_{\1}\,,\qquad H_{\3}=dB_{\2}+\frac{1}{2}F_{\2}\wedge A_{\1}\,.
\eea
Although the scalar potential has no stationary point for \(g\ne0\),
the theory admits a half-supersymmetric \(\mathrm{Mink}_4\times S^2\)
vacuum with a magnetic monopole on \(S^2\)~\cite{Salam:1984cj}.
Gibbons, G\"uven and Pope showed that this is the unique nonsingular
solution with a compact internal two-manifold and a maximally symmetric
four-dimensional spacetime~\cite{Gibbons:2003vacuum}. The model can
itself be obtained from a consistent reduction of type I or heterotic
supergravity on \(\mathcal H^{2,2}\times S^1\)~\cite{Cvetic:2003origin}.
It also admits a consistent Pauli reduction on \(S^2\) retaining all
three \(SU(2)\) gauge fields~\cite{Gibbons:2003pauli}. Supergravity models
with Mink$_4\times S^2$ can also be found in \cite{Kerimo:2003am,Kerimo:2004md}.

It should be pointed out that the Salam-Sezgin model by itself is
anomalous. For one tensor multiplet, cancellation of the irreducible
gravitational anomaly requires \(n_H-n_V=244\), where \(n_H\) and
\(n_V\) are the numbers of hypermultiplets and vector multiplets
respectively. In the present case we have \(n_H=0\) and \(n_V=1\).
Anomaly-free extensions of the model were studied in
\cite{Randjbar-Daemi:1985tdc,Avramis:2005qt,Avramis:2005hc,Becker:2023zyb,Becker:2025xgy,Suzuki:2005vu,Becker:2026etl,Guo:2026Diag,Guo:2025dS}. In these models the matter
content is enlarged and the remaining factorized anomalies are
cancelled by the Green-Schwarz mechanism. In our notation the gauge kinetic function
for the gauged \(U(1)\) takes the form
\(f=v e^{\varphi/2}+\tilde v e^{-\varphi/2}\).
For \(v\ne0\), the second term is suppressed relative to the first
by a factor of \(\lvert\tilde v/v\rvert e^{-\varphi}\) at weak coupling.
Thus, provided that the additional fields can consistently be set to their
background values and higher derivative corrections are small, the
Salam-Sezgin equations can arise as the leading approximation to those
of an anomaly-free model.

To see how the squashing of the three-sphere arises, we recall the supersymmetric
dyonic string of G\"uven et al.~\cite{Gueven:2003uw}. In the radial
coordinate introduced in \cite{Ma:2023tcj} and with our choice
of sign for the electric charge, the solution is given by
\bea
ds^2&=&
\frac{1}{\sqrt{H_QH_P}}(-dt^2+dz^2)
+\sqrt{H_QH_P}
\Big[
\zeta\,dr^2+\frac{r^2}{4}
\big(\sigma_3^2+\xi d\Omega_2^2\big)
\Big]\,,\controw
B_{\2}&=&(1-H_Q^{-1})dt\wedge dz+
\frac{P}{4}(1+\xi u)\,d\phi_1\wedge d\phi_2\,,\qquad
A_{\1}=-k\sigma_3\,,\qquad
e^{\varphi}=\frac{H_Q}{H_P}\,,\controw
H_P&=&\frac{P}{r^2}\,,\qquad H_Q=1+\frac{Q}{r^2}\,,\qquad
\xi=1+\frac{2k^2}{P}\,,\qquad
\zeta=\frac{\xi}{1-2g^2P\xi}\,.\label{background}
\eea
Here \(u=\cos\theta\), \(\sigma_3=d\phi_1+u\,d\phi_2\) and
\(d\Omega_2^2=d\theta^2+\sin^2\theta\,d\phi_2^2\).
The constants \(P\) and \(Q\) are the magnetic and electric charge parameters
associated with \(H_{\3}\), whilst \(k\) is the magnetic dipole
parameter associated with \(F_{\2}\). Supersymmetry requires
\(g(P+2k^2)=k\) on the branch considered here, implying \(\zeta=\xi^2\).
We see that for \(g\ne0\) and \(P>0\), one cannot set \(k\) to zero.
Consequently \(\xi>1\) and the three-sphere is necessarily squashed.

The non-extremal generalization of \eqref{background} and the
quantization of the charges were studied in \cite{Ma:2023tcj}.
It was subsequently shown in \cite{Ma:2023rdq} that the
\(U(1)_R\) gauging preserves the T-duality symmetry of the theory
reduced on a circle. This observation was used to construct boosted
dyonic strings with two equal angular momenta. However, the main difficulty
lies in obtaining a rotating magnetic string with two independent rotation
parameters \(a\) and \(b\). In the equal rotation case the Maxwell potential
in \eqref{background} can be left
unchanged. We find that for \(a\ne b\) it acquires a time component
proportional to \(k(a-b)\cos\theta/\Sigma\), where \(\Sigma\) is given
in \eqref{solution}. Having obtained this seed solution, we can generate
the electric string charge by a boost followed by the T-duality
transformation. A second boost introduces momentum along the string.

In the supersymmetric limit \eqref{BPS limit} we find that
\(J_a+J_b\) vanishes whilst \(J_a-J_b\) can remain finite. Had we set
\(a=b\) to begin with, both angular momenta would have vanished.
The rotating BPS string with \(J_a=J_b\) in \cite{Ma:2023rdq}
corresponds to a different limiting procedure. We find that the two terms in the non-extremal entropy
\eqref{black hole entropy rewrite} are the natural variables
\(S_{L,R}=(S_+\pm S_-)/2\), up to an interchange of the two sectors.
Can one account for both terms using the Cardy formula? By keeping
the momentum boost finite in a suitable decoupling limit, we obtain
a non-extremal BTZ black hole~\cite{Banados:1992wn}. The Brown-Henneaux
central charge~\cite{Brown:1986nw} and the Cardy formula~\cite{Cardy:1986ie}
then reproduce \(S_L\) and \(S_R\) separately.

The paper is organized as follows. In Secs.~\ref{Non-extremal black string solution} and \ref{Black string thermodynamics} we present the solution and derive its thermodynamics. In Sec.~\ref{The supersymmetric limit and Killing spinors} we obtain the Killing spinors. We study the two limits
in Sec.~\ref{Near-horizon geometry and the Cardy formula} and conclude in Sec.~\ref{Conclusion}.

\section{Non-extremal black string solution}\label{Non-extremal black string solution}

We begin with a rotating magnetic string. Throughout this section, we have
\(s_i=\sinh\delta_i\) and \(c_i=\cosh\delta_i\) for \(i=1,2,3\).
In terms of the one-forms \(K_I\) defined below, the seed solution reads
\bea
ds^2&=&\frac{1}{\sqrt{H_P}}\Big[-dt^2+dz^2-\frac{k^2}{2\Sigma^2}K_3^2
\Big]+\sqrt{H_P}\Bigg\{
\zeta\frac{\Sigma}{\Delta_r}dr^2+\frac{\xi\Sigma}{4}(\sigma_3^2+d\Omega_2^2)+K_1^2-K_2^2
\Bigg\}\,,\controw
B_{\2}&=&\frac{\mu s_3c_3}{2}(1+\xi u)d\phi_1\wedge d\phi_2-H_PK_1\wedge K_2\,,\qquad A_{\1}=-\frac{k}{\Sigma}K_3\,,\qquad
e^\varphi=H_P^{-1}\,.\label{black string magnetic}
\eea
The three one-forms are
\bea
K_1&=&\frac{dt}{\sqrt{s_3c_3}}-\frac{1}{4}\Big[
(a+b)\sigma_3-\sqrt{\xi}(a-b)(ud\phi_1+d\phi_2)
\Big]\,,\controw
K_2&=&\frac{1}{4}\Big[
(a+b)\sigma_3+\sqrt{\xi}(a-b)(ud\phi_1+d\phi_2)
\Big]\,,\controw
K_3&=&\Sigma\sigma_3+\frac{(a-b)u}{\sqrt{\xi}}(K_1-K_2)\,.\label{K 1 form magnetic}
\eea
The remaining quantities are given by
\bea
\xi&=&1+\frac{k^2}{\mu s_3c_3}\,,\qquad \zeta=\frac{\xi}{1-4g^2\xi\mu s_3c_3}\,,\qquad H_P=\frac{2\mu s_3c_3}{\Sigma}\,,\controw
\Sigma&=&r^2+\frac{a^2+b^2}{2}+\frac{a^2-b^2}{2\sqrt{\xi}}u\,,\qquad
\Delta_r=\frac{(r^2+a^2)(r^2+b^2)}{r^2}-2\mu\,,\cr 
\sigma_3&=&d\phi_1+ud\phi_2\,,\qquad
d\Omega_2^2=\frac{du^2}{1-u^2}+(1-u^2)d\phi_2^2\,.\label{solution}
\eea
We set \(P=2\mu s_3c_3>0\) and require \(1-2g^2 P\xi>0\) so that
\(\zeta>0\). For a non-extremal outer horizon we take
\(2\mu>(|a|+|b|)^2\). The largest positive zero of \(\Delta_r\) is then
\[
 r_h^2=\tfrac12\left[2\mu-a^2-b^2+
 \sqrt{\big(2\mu-(a+b)^2\big)\big(2\mu-(a-b)^2\big)}\right].
\]
To see the role of \(\xi\), set \(a=b\) and restrict the metric to a surface
of constant \(t,z,r\). The induced metric is
\be
ds^2_{\rm ang}=\frac{\sqrt{H_P}\Sigma}{4}(\sigma_3^2+\xi d\Omega_2^2)\,.
\ee
The metric of the unit round three-sphere is \(d\Omega_3^2=\tfrac14(\sigma_3^2+d\Omega_2^2)\). Thus \(\xi\) measures the squashing of the three-sphere.

The seed carries a magnetic string charge and also a Maxwell dipole charge.
Following \cite{Ma:2023rdq}, we first rescale the coordinates and
apply a trombone transformation with \(X_1>0\),
\bea
&&(t,z)\mapsto(X_1t,X_1z)\,,\controw
&&ds^2\mapsto X_1^{-1}ds^2\,,\qquad
e^\varphi\mapsto X_1^{-2}e^\varphi\,,\qquad
G_6\mapsto X_1^{-2}G_6 \,.
\eea
The rescaled \(K_1\) also enters \(K_3\). The modified quantities are
\bea
ds^2&=&\frac{1}{X_1\sqrt{H_P}}
 \Big[-X_1^2dt^2+X_1^2dz^2-\frac{k^2}{2\Sigma^2}K_3^2\Big]\controw
&&+\frac{\sqrt{H_P}}{X_1}
 \Big[\zeta\frac{\Sigma}{\Delta_r}dr^2
 +\frac{\xi\Sigma}{4}\big(\sigma_3^2+d\Omega_2^2\big)
 +K_1^2-K_2^2\Big]\,,\controw
e^\varphi&=&\frac{1}{X_1^2H_P}\,,\qquad
K_1=\frac{X_1\,dt}{\sqrt{s_3c_3}}
 -\frac14\left[(a+b)\sigma_3
 -\sqrt{\xi}(a-b)(u\,d\phi_1+d\phi_2)\right]\,.
\eea
We generate the electric charge by a boost and T-duality \cite{Ma:2023rdq} along the string
and then introduce longitudinal momentum by a second boost. With the
corresponding rapidities \(\delta_1\) and \(\delta_2\), the fields become
\bea
ds^2&=&\frac{1}{X_1}\sqrt{\frac{H_Q}{H_P}}
 \Big[-X_1^2(c_2dt+s_2dz)^2+(s_2dt+c_2dz)^2
       -\frac{k^2}{2\Sigma^2}K_3^2\Big]\controw
&&+\frac{\sqrt{H_PH_Q}}{X_1}
 \Big[\zeta\frac{\Sigma}{\Delta_r}dr^2
 +\frac{\xi\Sigma}{4}\big(\sigma_3^2+d\Omega_2^2\big)
 +\frac{K_1^2-K_2^2}{H_Q}\Big]\,,\controw
B_{\2}&=&\frac{\mu s_3c_3}{2}(1+\xi u)d\phi_1\wedge d\phi_2
       -\frac{H_P}{H_Q}K_1\wedge K_2\,,\controw
A_{\1}&=&-\frac{k}{\Sigma}K_3\,,\qquad
e^\varphi=\frac{H_Q}{X_1^2H_P}\,,\qquad
H_Q=1+\frac{2\mu s_1^2}{\Sigma}\,,\controw
K_1&=&\frac{X_1c_1}{\sqrt{s_3c_3}}(c_2dt+s_2dz)
 -\frac14\Big[(a+b)\sigma_3
 -\sqrt{\xi}(a-b)(u\,d\phi_1+d\phi_2)\Big]\,,\controw
K_2&=&-\frac{s_1}{\sqrt{s_3c_3}}(s_2dt+c_2dz)
 +\frac14\Big[(a+b)\sigma_3
 +\sqrt{\xi}(a-b)(u\,d\phi_1+d\phi_2)\Big]\,,\controw
K_3&=&\Sigma\sigma_3+\frac{(a-b)u}{\sqrt{\xi}H_Q}(K_1-K_2)\,.
\eea
We now undo the trombone rescaling and rescale the boosted spatial coordinate
according to
\bea
&&ds^2\mapsto X_1ds^2\,,\qquad
e^\varphi\mapsto X_1^2e^\varphi\,,\qquad
G_6\mapsto X_1^2G_6 \,,\controw
&&c_2t+s_2z\mapsto c_2t+s_2z\,,\qquad
s_2t+c_2z\mapsto X_1^{-1}(s_2t+c_2z)\,.
\eea
The resulting dyonic string is
\bea
ds^2&=&\sqrt{\frac{H_Q}{H_P}}\Big[
-X_1^2(c_2dt+s_2dz)^2+X_1^{-2}(s_2dt+c_2dz)^2-\frac{k^2}{2\Sigma^2}K_3^2
\Big]\controw
&&+\sqrt{H_PH_Q}\Bigg\{
\zeta\frac{\Sigma}{\Delta_r}dr^2+\frac{\xi\Sigma}{4}(
\sigma_3^2+d\Omega_2^2
)+\frac{K_1^2-K_2^2}{H_Q}
\Bigg\}\,,\controw
B_{\2}&=&\frac{\mu s_3c_3}{2}(
1+\xi u
)d\phi_1\wedge d\phi_2-\frac{H_P}{H_Q}K_1\wedge K_2\,,\controw
A_{\1}&=&-\frac{k}{\Sigma}K_3\,,\qquad e^\varphi=\frac{H_Q}{H_P}\,,\qquad H_Q=1+\frac{2\mu s_1^2}{\Sigma}.\label{black hole 3 charges}
\eea
The one-forms in this expression are
\bea
K_1&=&\frac{X_1c_1}{\sqrt{s_3c_3}}(c_2dt+s_2dz)-\frac{1}{4}\Big[
(a+b)\sigma_3-\sqrt{\xi}(a-b)(ud\phi_1+d\phi_2)
\Big]\,,\controw
K_2&=&-\frac{s_1}{X_1\sqrt{s_3c_3}}(s_2dt+c_2dz)+\frac{1}{4}\Big[
(a+b)\sigma_3+\sqrt{\xi}(a-b)(ud\phi_1+d\phi_2)
\Big]\,,\controw
K_3&=&\Sigma\sigma_3+\frac{(a-b)u}{\sqrt{\xi}H_Q}(K_1-K_2)\,.
\eea
All remaining functions are given in \eqref{solution}. Setting \(X_1=1\) and
\(\delta_1=\delta_2=0\) recovers the magnetic seed.

Having obtained the local solution, we now analyse to the its global structure. The angular Killing fields that vanish on the two axes \(u=\pm1\) are
\be
\ell_\pm=\partial_{\phi_1}\mp\partial_{\phi_2}\,,\qquad \ell_\pm^2\big|_{u=\pm1}=0\,.
\ee
Regularity at both axes requires that $\ell_+$ and $\ell_-$ should independently generate $2\pi$ period. This can be achieved by requiring $(\phi_1,\phi_2)$ have $(4\pi, 2\pi)$ periods or equivalently $(2\pi, 4\pi)$ periods. The upshot is that we have
\be
\int d\phi_1 \int d\phi_2 = 8\pi^2\,.
\ee
For fixed normalization of time and a prescribed identification of the
string coordinate, the rescaling \(X_1\) can change the global solution.
In the equal-rotation limit, \(X_1=1\) and \(X_1=\sqrt{s_3/c_3}\)
give the two choices studied in \cite{Ma:2023rdq}.

To examine causality, first take \(z\) to be noncompact and define
\be
\bar t=X_1(c_2t+s_2z)\,,\qquad
\bar z=X_1^{-1}(s_2t+c_2z)\,.
\ee
We use the following functions and one-forms to complete the squares
in the metric,
\bea
Y&=&r^2+2\mu s_1^2\,,\qquad
\Sigma_Q=\Sigma+2\mu s_1^2\,,\qquad
\mathcal{P}(Y)=(Y+a^2)(Y+b^2)\,,\controw
\lambda&=&\frac{a^2-b^2}{2\sqrt{\xi}\,\Sigma_Q}\,,\qquad
C=\frac{\mathcal{P}(Y)}{\Sigma_Q^2}+\xi(1-u^2)\lambda^2\,,\qquad
\beta=u-\frac{\xi(1-u^2)\lambda}{C}\,,\controw
\omega_1&=&\frac{a+b}{\sqrt{s_3c_3}\,\mathcal{P}(Y)}
\Big[-(Y+ab)c_1d\bar{t}+(Y+a^2+b^2-ab)s_1d\bar{z}\Big]\,,\controw
\omega_2&=&\frac{a-b}{\sqrt{\xi s_3c_3}\,\mathcal{P}(Y)}
\Big[(Y-ab)c_1d\bar{t}+(Y+a^2+b^2+ab)s_1d\bar{z}\Big]\,.\label{eq:angularforms}
\eea
The metric then takes the form
\bea
ds^2&=&\sqrt{\frac{H_Q}{H_P}}\Bigg\{
\frac{2\mu s_3c_3\zeta}{\Delta_r}\,dr^2+
\frac{\mu s_3c_3\xi}{2(1-u^2)}\,du^2+\frac{\mu s_3c_3C}{2}
\Big(d\phi_1+\beta\,d\phi_2+\omega_1+\beta\,\omega_2\Big)^2\controw
&&+\frac{\mu s_3c_3\xi(1-u^2)\mathcal{P}(Y)}{2\Sigma_Q^2 C}
\Big(d\phi_2+\omega_2\Big)^2
+\frac{N}{\mathcal{P}(Y)}
\Big(d\bar{z}+\frac{2\mu ab\,s_1c_1}{N}d\bar{t}\Big)^2
-\frac{r^2\Delta_r}{N}d\bar{t}^2\Bigg\}\,,\controw
N&=&r^2(Y+a^2+b^2)+a^2b^2 \,.\label{eq:squares}
\eea
For \(r>r_h\) and \(-1<u<1\), the three spatial squares involving the
angular and longitudinal coordinates have positive coefficients,
\be
\sqrt{\frac{H_Q}{H_P}}\frac{\mu s_3c_3C}{2}>0\,,\qquad \sqrt{\frac{H_Q}{H_P}}\frac{\mu s_3c_3\xi(1-u^2)\mathcal{P}(Y)}{2\Sigma_Q^2 C}>0\,,\qquad
\sqrt{\frac{H_Q}{H_P}}\frac{N}{\mathcal{P}(Y)}>0\,.
\ee
The axes are regular in the angular coordinates specified above.
The normal to the \(\bar t=\mathrm{const.}\) slices is timelike,
\be
g^{\bar t\bar t}=-\sqrt{\frac{H_P}{H_Q}}\frac{N}{ r^2\Delta_r}<0\,,
\qquad (r>r_h)\,.
\ee
Thus \(\bar t\) is a global time function in the exterior on the covering
space. This excludes closed timelike curves there for every \(X_1>0\).

For the quotient \(z\sim z+2\pi R_z\) at fixed \(t\), the coordinate
\(\bar t\) generally shifts under the identification. We must therefore
test a single-valued time function. The leading asymptotic norm of the
identification vector is
\begin{equation}
 g_{zz}=\frac{r}{\sqrt{P}}\frac{c_2^2}{X_1^2}(1-\eta^2)+O(r^{-1}),
 \qquad \eta=X_1^2\tanh\delta_2\,.
 \label{eq:eta}
\end{equation}
Requiring the circle to be spacelike at leading order gives
\(|\eta|<1\), which allows \(X_1=1\) for every finite boost.
In fact, this condition suffices throughout the exterior. Inverting the
last two squares in the metric gives
\begin{align}
 g^{tt}&=-\sqrt{\frac{H_P}{H_Q}}\frac{c_2^2}{X_1^2}
 \frac{\mathcal F(r^2)}{r^2\Delta_r}\,,\nonumber\\
 \mathcal F(r^2)&=(1-\eta^2)N+4\mu ab\,s_1c_1\eta
 +2\mu\big[r^2+(2\mu-a^2-b^2)s_1^2\big]\eta^2\,.
 \label{eq:time}
\end{align}
On the horizon, \(\mathcal F(r_h^2)=2\mu(r_h c_1+ab\,s_1\eta/r_h)^2>0\).
Moreover,
\[
 \frac{d\mathcal F}{d(r^2)}
 =(1-\eta^2)(2r^2+2\mu s_1^2+a^2+b^2)+2\mu\eta^2>0\,.
\]
Hence \(t\) is a global time function on this quotient for \(r>r_h\).
We exclude the case \(|\eta|=1\), for which the leading asymptotic
norm vanishes.

\section{Black string thermodynamics}
\label{Black string thermodynamics}

\subsection{The first law}

We quote the entropy, mass, longitudinal momentum and angular momenta
per unit coordinate length in \(z\). We choose \(\mathcal D>0\), as holds for \(|\eta|<1\).
We normalize the charges by the transverse fluxes, and \(\Omega_3=2\pi^2\) is the volume of the unit round three-sphere. We define
\be
\mathcal{D}=r_h^2c_{12}X_1^{-1}+abs_{12}X_1,\qquad c_{12}=c_1c_2\,,\qquad s_{12}=s_1s_2\,.
\ee
To specify our angular normalization, the horizon generator is
\[
 K=\partial_t+V_z\partial_z+
 \tfrac12(\Omega_a+\Omega_b)\partial_{\phi_1}
 +\tfrac12(\Omega_b-\Omega_a)\partial_{\phi_2}\,.
\]
Thus \(J_a\) and \(J_b\) are conjugate to the angular velocities multiplying
\(\ell_+/2\) and \(\ell_-/2\), respectively. The thermodynamic quantities are
\bea
S&=&\frac{\Omega_3}{2G_6}\frac{\xi\mu\sqrt{s_3c_3}}{r_h}\mathcal{D}\,,\qquad T=\frac{r_h^4-a^2b^2}{4\pi\sqrt{\zeta s_3c_3}\mu r_h\mathcal{D}}\,,\qquad
V_z=-\frac{r_h^2c_1s_2X_1^{-1}+abs_1c_2X_1}{\mathcal{D}}\,,\controw
\Phi_e&=&\frac{r_h^2s_1c_2X_1^{-1}+abc_1s_2X_1}{\mathcal{D}}\,,\qquad \Omega_a=\frac{1}{2\mu\sqrt{s_3c_3}\mathcal{D}}\Big[
(a+b)(r_h^2+ab)+\frac{(a-b)(r_h^2-ab)}{\sqrt{\xi}}
\Big]\,,\controw
\Omega_b&=&\frac{1}{2\mu\sqrt{s_3c_3}\mathcal{D}}\Big[
(a+b)(r_h^2+ab)-\frac{(a-b)(r_h^2-ab)}{\sqrt{\xi}}
\Big]\,,\qquad Q_e=\frac{\Omega_3}{4\pi G_6}\frac{\mu\xi}{\sqrt{\zeta}}s_1c_1\,,\controw
P_z&=&-\frac{\Omega_3}{4\pi G_6}\frac{\mu\xi}{\sqrt{\zeta}}s_2c_2\,,\qquad Q_m=\frac{\Omega_3}{4\pi G_6}\mu s_3c_3\,,\qquad Q_D=\frac{\Omega_3}{2\pi G_6}k\,,\controw
J_a&=&\frac{\Omega_3}{16\pi G_6}\frac{\mu\xi\sqrt{s_3c_3}}{\sqrt{\zeta}}\Big[
(a+b)(c_{12}X_1^{-1}-s_{12}X_1)+\sqrt{\xi}(a-b)(c_{12}X_1^{-1}+s_{12}X_1)
\Big]\,,\controw
J_b&=&\frac{\Omega_3}{16\pi G_6}\frac{\mu\xi\sqrt{s_3c_3}}{\sqrt{\zeta}}\Big[
(a+b)(c_{12}X_1^{-1}-s_{12}X_1)-\sqrt{\xi}(a-b)(c_{12}X_1^{-1}+s_{12}X_1)
\Big]\,.\label{eq:thermo}
\eea
In the gauge choice associated with the solution \eqref{black hole 3 charges}, the electric potential is
given by the value on the horizon \(\Phi_e=[B_{\2}(K,\partial_z)-\tfrac12 A_{\1}(K)A_{\1}(\partial_z)]_{r_h}\).
The second term cancels the angular dependence of the first, and both
terms vanish at infinity. Since \(P\) and \(k\) enter the asymptotic data, we first restrict the
variations to \(\delta Q_m=\delta Q_D=0\) at fixed \(g\) and \(G_6\).
On this space of solutions the first law reads
\be
\delta M=T\delta S+\Phi_e\delta Q_e+V_z\delta P_z+\Omega_a\delta J_a+\Omega_b\delta J_b\,.\label{eq:firstlaw}
\ee
This prescription fixes \(M\) up to a function of the fixed charges.
Ref.~\cite{Ma:2023rdq} subsequently allowed the dipole charge to vary
and inferred its potential from the first law. In this paper, we shall keep both charges
fixed throughout.

Using \(\Delta_r(r_h)=0\) to eliminate \(\delta r_h\), we obtain
\bea
&&\frac{\Omega_3}{8\pi G_6}\frac{\xi}{\sqrt{\zeta}}\Theta=T\delta S+\Phi_e\delta Q_e+V_z\delta P_z+\Omega_a\delta J_a+\Omega_b\delta J_b\,,\controw
&&\Theta=\delta[\mu(c_1^2+s_1^2+c_2^2+s_2^2)]-2\mu\delta\log X_1\,.
\eea
Here \(X_1\) is constant on spacetime but may vary across the family
of solutions. Since \(\xi\) and \(\zeta\) are fixed, local integrability
of \eqref{eq:firstlaw} is equivalent to
\[
 \delta\Theta=-2\,\delta\mu\wedge\delta\log X_1=0\,.
\]
Thus \(X_1\) can depend on the varying parameters only through \(\mu\).
Allowing for dependence on the fixed data, we write
\(X_1=X_1(\mu,P,k)\). Up to the choice of reference mass,
\be
M=\frac{\Omega_3}{8\pi G_6}\frac{\xi}{\sqrt{\zeta}}\Big[
\mu(c_1^2+s_1^2+c_2^2+s_2^2)-2\int \mu d\log X_1
\Big]\,.
\ee
For \(X_1=(s_3/c_3)^{\alpha/2}\) with fixed \(\alpha\), the identity
\(\mu(c_3^2+s_3^2)=\sqrt{\mu^2+P^2}\) gives the following choice of primitive,
\be
M=\frac{\Omega_3}{8\pi G_6}\frac{\mu \xi}{\sqrt{\zeta}}\Big[
c_1^2+s_1^2+c_2^2+s_2^2+\alpha(c_3^2+s_3^2)
\Big]\,.\label{Mass alpha}
\ee
For the outer horizon, the identities
\be
r_h+\frac{ab}{r_h}=\sqrt{2\mu-(a-b)^2}\,,\qquad
r_h-\frac{ab}{r_h}=\sqrt{2\mu-(a+b)^2}\,,
\ee
allow us to separate the two rotational contributions to the entropy,
\be
S=\frac{\Omega_3}{4G_6}\xi\mu\sqrt{s_3c_3}\Big[
(c_{12}X_1^{-1}+s_{12}X_1)\sqrt{2\mu-(a-b)^2}+(c_{12}X_1^{-1}-s_{12}X_1)\sqrt{2\mu-(a+b)^2}
\Big]\,.\label{black hole entropy rewrite}
\ee

\subsection{Natural variables and the entropy product}
\label{sec:natural}

The two terms in \eqref{black hole entropy rewrite} have a simple
interpretation in terms of the outer and inner horizon entropies.
Let \(r_+=r_h\) and \(r_-\) denote the two positive roots of
\(\Delta_r=0\). For definiteness we first take \(ab>0\),
\(\delta_1,\delta_2>0\) and \(|\eta|<1\). We have
\begin{equation}
 r_+r_-=ab,\qquad r_+\pm r_-=\sqrt{2\mu-(a\mp b)^2}\,.
 \label{eq:radii}
\end{equation}
Evaluating the area on either horizon, we obtain
\begin{equation}
 S_\pm=\frac{\Omega_3}{2G_6}\xi\mu\sqrt{s_3c_3}
 \left(c_{12}X_1^{-1}r_\pm+s_{12}X_1r_\mp\right).
 \label{eq:horizonent}
\end{equation}
Following \cite{Cvetic:1997EH,Hristov:2023NV,Hristov:2025NV},
we introduce the natural variables
\begin{equation}
 S_{L,R}=\frac12(S_+\pm S_-),\qquad
 \beta_{L,R}=\frac12(\beta_+\pm\beta_-),\qquad
 \beta_\pm=\frac{1}{T_\pm}\,,
 \label{eq:nv}
\end{equation}
where \(T_\pm\) are given by \eqref{eq:thermo} with \(r_h=r_\pm\).
In particular \(T_-<0\). Throughout, the upper and lower signs in
expressions for the two sectors refer to \(L\) and \(R\), respectively.
We find
\begin{align}
 S_{L,R}&=\frac{\Omega_3}{4G_6}\xi\mu\sqrt{s_3c_3}
 (c_{12}X_1^{-1}\pm s_{12}X_1)\sqrt{2\mu-(a\mp b)^2}\,,\nonumber\\
 \beta_{L,R}&=\frac{2\pi\mu\sqrt{\zeta s_3c_3}
 (c_{12}X_1^{-1}\mp s_{12}X_1)}{\sqrt{2\mu-(a\mp b)^2}}\,.
 \label{eq:natural}
\end{align}
Thus the first and second terms in \eqref{black hole entropy rewrite}
are \(S_L\) and \(S_R\), respectively.\footnote{For either sign of
\(ab\ne0\), one has \(r_+r_-=|ab|\). If the two terms in
\eqref{black hole entropy rewrite} are denoted by \(U,V\), the
positive-area prescription gives \(S_+=U+V\) and \(S_-=|U-V|\).
The two labels are interchanged when \(U<V\).}

It is instructive to see how the angular velocities enter the two
first laws. For any of the potentials \(Y=\Phi_e,V_z,\Omega_a,\Omega_b\),
let
\begin{equation}
 \omega^Y_{L,R}=\tfrac12(\beta_+Y_+\pm\beta_-Y_-)\,.
 \label{eq:weighted}
\end{equation}
At fixed magnetic and dipole charges the first law
\eqref{eq:firstlaw} holds at both horizons, with the same mass.
Indeed, using \(\Delta_r(r_\pm)=0\) to eliminate \(\delta r_\pm\)
gives the same one-form \(\Theta\) in both cases. Taking the half
sum and half difference gives
\begin{equation}
 \delta S_i=\beta_i\delta M-\omega_i^{\Phi_e}\delta Q_e
 -\omega_i^{V_z}\delta P_z-\omega_i^{\Omega_a}\delta J_a
 -\omega_i^{\Omega_b}\delta J_b\,,\qquad i=L,R\,.
 \label{eq:nvlaw}
\end{equation}
Using \eqref{eq:thermo} and \eqref{eq:radii}, we obtain
\begin{equation}
 \omega_L^{\Omega_a}=-\omega_L^{\Omega_b}
 =2\pi\sqrt{\frac{\zeta}{\xi}}\,\frac{a-b}{r_++r_-}\,,\qquad
 \omega_R^{\Omega_a}=\omega_R^{\Omega_b}
 =2\pi\sqrt{\zeta}\,\frac{a+b}{r_+-r_-}\,.
 \label{eq:angnv}
\end{equation}
Thus the angular terms in the first laws for \(S_L\) and \(S_R\)
involve \(J_a-J_b\) and \(J_a+J_b\), respectively.

A further consequence of \eqref{eq:natural} is that the entropy product
is independent of the mass, as in the examples studied in
\cite{Cvetic:2010Area}. Using \eqref{eq:thermo}, we find
\begin{equation}
 S_+S_-=S_L^2-S_R^2
 =4\pi^2\zeta\left[(J_a+J_b)^2-\frac{(J_a-J_b)^2}{\xi}
                         -P Q_eP_z\right] .
 \label{eq:product}
\end{equation}
Here \(P=8\pi G_6Q_m/\Omega_3\), and \(\xi\) and \(\zeta\) are
fixed by \(Q_m,Q_D\) and \(g\) at fixed \(G_6\). The dependence on
\(X_1\) has also dropped out. On the other branch described above,
the product is the absolute value of the right hand side.

For later use, we specialize to \(X_1=1\) and choose the mass
in \eqref{Mass alpha} with \(\alpha=0\). We compactify \(z\) with
period \(2\pi R_z\) and denote the total quantities by
\begin{align}
 (\mathcal M,Q,p,\mathcal J_a,\mathcal J_b)
 &=2\pi R_z(M,Q_e,-P_z,J_a,J_b),\qquad
 \mathcal S_i=2\pi R_z S_i\,.\label{eq:totals}
\end{align}
The sign of \(p\) is chosen so that \(p>0\) for \(\delta_2>0\).
Since \(c_{12}\pm s_{12}=\cosh(\delta_1\pm\delta_2)\), we have
\begin{equation}
 \mathcal M^2-(Q\mp p)^2
 =4\left(\frac{\Omega_3 R_z\xi\mu}{4G_6\sqrt{\zeta}}\right)^2
 \cosh^2(\delta_1\pm\delta_2)\,.
 \label{eq:elim}
\end{equation}
It follows that the two entropies can be expressed entirely in
terms of conserved quantities,
\begin{align}
 \left(\frac{\mathcal S_{L,R}}{2\pi}\right)^2
 &=\zeta\left\{\frac P4\left[\mathcal M^2-(Q\mp p)^2\right]
                 -j_{L,R}^2\right\},\nonumber\\
 j_L&=\frac{\mathcal J_a-\mathcal J_b}{\sqrt{\xi}}\,,\qquad
 j_R=\mathcal J_a+\mathcal J_b\,.
 \label{eq:entropycharge}
\end{align}
In particular \(\mathcal S_L\beta_L=\mathcal S_R\beta_R
=\pi^2\zeta P\mathcal M\), as can also be seen by differentiating
\eqref{eq:entropycharge} with respect to \(\mathcal M\) at fixed
charges, angular momenta and \(R_z\).

\section{The supersymmetric limit and Killing spinors}
\label{The supersymmetric limit and Killing spinors}

We use the Killing spinor equations \cite{Ma:2023rdq}, associated with the supersymmetric transformations of gravitino, dilatino and gaugino. They are
\bea
&&(\nabla_\mu-\mathrm{i}gA_\mu+\frac{1}{48}e^{\frac{1}{2}\varphi}H_{\alpha\beta\gamma}^+
\Gamma^{\alpha\beta\gamma}\Gamma_\mu)\epsilon=0\,,\controw
&&(\Gamma^\mu\partial_\mu\varphi-\frac{1}{6}e^{\frac{1}{2}\varphi}
H_{\mu\nu\rho}^-\Gamma^{\mu\nu\rho})\epsilon=0\,,\qquad (e^{\frac{1}{4}\varphi}F_{\mu\nu}\Gamma^{\mu\nu}
-8\mathrm{i}ge^{-\frac{1}{4}\varphi})\epsilon=0\,.\label{Killing spinor}
\eea
Here \(H_{\3}^\pm=\tfrac12(H_{\3}\pm\star H_{\3})\). To derive the bosonic solution with Killing spinors, we first take an extremal scaling limit and then impose the extra condition required by supersymmetry. Specifically, we let \(\mu_0,a_0,b_0,\delta_i^{(0)}\) and \(\chi\) be fixed. For a
dimensionless parameter \(\varepsilon\to0^+\), set
\be
\mu=\varepsilon\mu_0\,,\quad a=\sqrt{\varepsilon}a_0\,,\quad
 b=\sqrt{\varepsilon}b_0\,,\quad e^{\delta_i}=\frac{e^{\delta_i^{(0)}}}{\sqrt{\varepsilon}}\,,\quad
 X_1=1-\frac{\chi}{4}\varepsilon+O(\varepsilon^2)\,.\label{BPS limit}
\ee
We hold \(g\) and \(k\) fixed and define
\bea
q_m&=&\lim_{\varepsilon\rightarrow0}2\mu s_3c_3\,,\qquad  q_e=\lim_{\varepsilon\rightarrow0}2\mu s_1^2\,,\qquad  q_z=\lim_{\varepsilon\rightarrow0}2\mu s_2^2\,,\controw
j&=&-\lim_{\varepsilon\rightarrow0}\mu(a-b)\sqrt{s_3c_3}(c_1c_2X_1^{-1}+s_1s_2X_1)\,.\label{eq:charges}
\eea
In particular,
\(j=-(a_0-b_0)\sqrt{q_eq_mq_z/(2\mu_0)}\).
Thus, the difference of the rotation parameters controls the surviving spin.
We restrict attention to \(q_e,q_m,q_z>0\) and \(j^2<q_eq_mq_z\), for
which the horizon has nonzero area. The limiting thermodynamic quantities are
\bea
T&=&0\,,\qquad \Phi_e=1\,,\qquad V_z=-1\,,\qquad \Omega_a=\Omega_b=0\,,\qquad S_{\rm BPS}=\frac{\Omega_3}{4G_6}\xi_{\mathrm{BPS}}\sqrt{q_eq_mq_z-j^2}\,,\controw
Q_e&=&\frac{\Omega_3}{8\pi G_6}\frac{\xi_{\mathrm{BPS}}}{\sqrt{\zeta_{\mathrm{BPS}}}}q_e\,,\qquad P_z=-\frac{\Omega_3}{8\pi G_6}\frac{\xi_{\mathrm{BPS}}}{\sqrt{\zeta_{\mathrm{BPS}}}}q_z\,,\qquad Q_m=\frac{\Omega_3}{8\pi G_6}q_m\,,\qquad Q_D=\frac{\Omega_3}{2\pi G_6}k\,,\controw
J_a&=&-J_b=-\frac{\Omega_3}{16\pi G_6}\frac{\xi_{\mathrm{BPS}}^{3/2}}{\sqrt{\zeta_{\mathrm{BPS}}}}j\,,\qquad \xi_{\mathrm{BPS}}=1+\frac{2k^2}{q_m}\,,\qquad \zeta_{\mathrm{BPS}}=\frac{\xi_{\mathrm{BPS}}}{1-2g^2q_m\xi_{\mathrm{BPS}}}\,.\label{thermodynamics BPS}
\eea
In this limit \(S_R\) vanishes and \(S_L\) approaches
\(S_{\mathrm{BPS}}\), in accord with \(J_a+J_b=0\). We use the subscript BPS for quantities evaluated on the
supersymmetric branch specified below. For the mass convention
in \eqref{Mass alpha}, expansion of \(X_1\) gives
\be
M=Q_e-P_z+\alpha\frac{\xi_{\mathrm{BPS}}}{\sqrt{\zeta_{\mathrm{BPS}}}}Q_m\,,\qquad \alpha=\frac{\chi q_m}{2\mu_0}\,.
\ee
On the supersymmetric branch \(\xi_{\mathrm{BPS}}/\sqrt{\zeta_{\mathrm{BPS}}}=1\).
At fixed \(Q_m\) the last term is a constant shift of the mass.

To take the limit of the local solution, we write the original coordinates as
\(t_{\rm old}=t\), \(z_{\rm old}=z-t\). In these coordinates the limiting
horizon generator is \(\partial_t\), and \eqref{black hole 3 charges} becomes
\bea
ds^2&=&\frac{1}{\sqrt{H_PH_Q}}\Big[
-2dtdz+\big(H_V-\frac{8k^2H_J^2u^2}{\xi_{\mathrm{BPS}}q_m^2H_Q}\big)dz^2
+\frac{2H_J}{\sqrt{\xi_{\mathrm{BPS}}}}dz\big(u\sigma_3+\xi_{\mathrm{BPS}}(1-u^2)d\phi_2\big)
\Big]\controw
&&+\sqrt{H_PH_Q}\Big[\zeta_{\mathrm{BPS}}dr^2+
\frac{r^2}{4}(\sigma_3^2+\xi_{\mathrm{BPS}}d\Omega_2^2)\Big]\,,\controw
B_{\2}&=&\frac{q_m}{4}(1+\xi_{\mathrm{BPS}}u)d\phi_1\wedge d\phi_2+(1-H_Q^{-1})dt\wedge dz-\sqrt{\xi_{\mathrm{BPS}}}\frac{H_J}{H_Q}dz\wedge(ud\phi_1+d\phi_2)\,,\controw
A_{\1}&=&-k\sigma_3-\frac{4kH_Ju}{\sqrt{\xi_{\mathrm{BPS}}}q_mH_Q}dz\,,\qquad e^{\varphi}=\frac{H_Q}{H_P}\,.\label{BPS solution}
\eea
The four radial functions are
\be
H_P=\frac{q_m}{r^2}\,,\qquad H_Q=1+\frac{q_e}{r^2}\,,\qquad H_J=-\frac{j}{2r^2}\,,\qquad H_V=1+\frac{q_z\chi}{2\mu_0}+\frac{q_z}{r^2}\,.
\ee

For a periodic string, we take \(H_V(\infty)=1+q_z\chi/(2\mu_0)>0\).
The inverse metric then obeys
\be
 g^{tt}=-\sqrt{H_PH_Q}\left[H_V(\infty)+
 \frac{1}{r^2}\left(q_z-\frac{j^2}{q_m(r^2+q_e)}\right)\right]<0
 \qquad (r>0)\,,
\ee
where the inequality follows from \(j^2<q_eq_mq_z\). Thus \(t\) remains
a time function in the extremal exterior.

Although the radial functions depend only on \(r\), the fields retain
explicit angular dependence. With \(u=\cos\theta\), we introduce the
left-invariant one-forms
\bea
\sigma_1&=&\cos\phi_1d\theta+\sin\phi_1\sin\theta d\phi_2\,,\controw
\sigma_2&=&-\sin\phi_1 d\theta+\cos\phi_1\sin\theta d\phi_2\,,\controw
\sigma_3&=&d\phi_1+\cos\theta d\phi_2\,.
\eea
In this notation, the metric of a unit round two-sphere is \(d\Omega_2^2=\sigma_1^2+\sigma_2^2\). A convenient orthonormal frame is
\bea
e^1-e^0&=&(H_PH_Q)^{-\frac{1}{4}}dz\,,\controw
e^1+e^0&=&(H_PH_Q)^{-\frac{1}{4}}\Big[-2dt+\frac{2H_J}{\sqrt{\xi_{\mathrm{BPS}}}}\big(\cos\theta\sigma_3+\xi_{\mathrm{BPS}}\sin^2\theta d\phi_2\big)+\big(H_V-\frac{8k^2H_J^2\cos^2\theta}{\xi_{\mathrm{BPS}}q_m^2H_Q}\big)dz
\Big]\controw
e^2&=&\frac{r\sqrt{\xi_{\mathrm{BPS}}}}{2}(H_PH_Q)^{\frac{1}{4}}\sigma_1\,,\qquad e^3=\frac{r\sqrt{\xi_{\mathrm{BPS}}}}{2}(H_PH_Q)^{\frac{1}{4}}\sigma_2\,,\qquad e^4=-\frac{r}{2}(H_PH_Q)^{\frac{1}{4}}\sigma_3\,,\controw
e^5&=&\sqrt{\zeta_{\mathrm{BPS}}}(H_PH_Q)^{\frac{1}{4}}dr\,.
\eea
For \(\Gamma^7=\Gamma^{012345}\) we impose the chirality condition
\be
(\Gamma^7+1)\epsilon=0\,.\label{chirality condition}
\ee
On the branch with \(\Gamma^{23}\epsilon_0=\mathrm i\epsilon_0\), the
gaugino equation requires \(gq_m\xi_{\mathrm{BPS}}=k\), or equivalently,
\be
g=\frac{k}{q_m+2k^2}\quad\Longrightarrow\quad
 \zeta_{\mathrm{BPS}}=\xi_{\mathrm{BPS}}^2\,.\label{BPS parameter}
\ee
Note that the squared relation alone does not fix the sign of \(gk\).
For the stated sign, the Killing spinor is
\bea
\epsilon=(H_PH_Q)^{-\frac{1}{8}}\epsilon_0\,,
\eea
where $\epsilon_0$ is a constant spinor satisfying the following projection conditions
\be
(\Gamma^{23}-\mathrm{i})\epsilon_0=0\,,\qquad (\Gamma^{2345}-1)\epsilon_0=0\,.\label{projection conditions}
\ee
For \(gk\ne0\) these two independent projections leave two of the eight
real supercharges. The rotating string thus preserves one quarter of the
supersymmetry.

It is worth mentioning that the spinor above is written in the gauge given in the solution \eqref{BPS solution}. Under the local transformation \(A_{\1}'=A_{\1}+\Lambda\,d\phi_1\),
with constant \(\Lambda\), invariance of \(H_{\3}\) requires
\be
B_{\2}\qquad \rightarrow\qquad B_{\2}'=B_{\2}+\frac{\Lambda}{2}d\phi_1\wedge A_{\1}\,.
\ee
The corresponding spinor transforms as
\be
\epsilon\qquad \rightarrow\qquad \epsilon'=e^{\mathrm{i}g\Lambda\phi_1}(H_PH_Q)^{-\frac{1}{8}}\epsilon_0\,.
\ee

\section{Near-horizon geometry and the Cardy formula}
\label{Near-horizon geometry and the Cardy formula}

We shall consider two different limits of the rotating string.
In the first, only \(S_L\) survives. In the second, both sectors
contribute and the two terms in \eqref{black hole entropy rewrite}
can be compared separately with the Cardy formula.

\subsection{The extremal string and supersymmetry enhancement}

We now take the near-horizon limit of the extremal rotating
string \eqref{BPS solution}. We shall first keep \(g\) and \(k\)
independent and see how the supersymmetry condition \eqref{BPS parameter}
arises in this limit. We shall then show how the angular momentum
enters the entropy even though it can be removed locally from the
metric on the squashed three-sphere.

We subtract the exact term \(dt\wedge dz\) from \(B_{\2}\),
suppress the subscript BPS on \(\xi\) and \(\zeta\), and define
\be
\ell=(q_eq_m)^{\frac{1}{4}}\,,\qquad \Delta=q_eq_mq_z-j^2\,.
\ee
We keep \(z\) fixed and introduce \((\tau,\rho)\) by
\be
r^2=\lambda\ell^2\rho\,,\qquad t=\frac{\sqrt{\zeta\Delta}}{2\lambda\ell^2}\tau\,.
\ee
Taking \(\lambda\to0^+\) removes the constant part of \(H_V\), including
its dependence on \(\chi\). We obtain
\bea
ds_{\mathrm{NH}}^2&=&\frac{\zeta\ell^2}{4}\Big(-\rho^2d\tau^2+\frac{d\rho^2}{\rho^2}\Big)
+\frac{\Delta}{\ell^6}\Big(dz-\frac{\sqrt{\zeta}\ell^4}{2\sqrt{\Delta}}\rho d\tau\Big)^2\controw
&&+\frac{\ell^2}{4}\Bigg\{
\Big(\sigma_3-\frac{2j\cos\theta}{\sqrt{\xi}\ell^4}dz\Big)^2
+\xi\Big[d\theta^2+\sin^2\theta\big(d\phi_2-\frac{2j}{\sqrt{\xi}\ell^4}dz\big)^2\Big]
\Bigg\}\,,\controw
B_{\2,\mathrm{NH}}&=&\frac{q_m}{4}(1+\xi \cos\theta)d\phi_1\wedge d\phi_2-\frac{\sqrt{\zeta\Delta}}{2q_e}\rho d\tau\wedge dz+\frac{\sqrt{\xi}j}{2q_e}dz\wedge(\cos\theta d\phi_1+d\phi_2)\,,\controw
A_{\1,\mathrm{NH}}&=&-k\Big(\sigma_3-\frac{2j\cos\theta}{\sqrt{\xi}\ell^4}dz\Big)\,,\qquad e^{\varphi_{\mathrm{NH}}}=\frac{q_e}{q_m}\,.\label{NH solution}
\eea
Making a local Lorentz transformation on the near-horizon limit
of the vielbein in Sec.~\ref{The supersymmetric limit and Killing spinors}, we obtain
\bea
e^0&=&-\frac{\sqrt{\zeta}\ell}{2}\rho d\tau\,,\qquad e^1=\frac{\sqrt{\Delta}}{\ell^3}dz-\frac{\sqrt{\zeta}\ell}{2}\rho d\tau\,,\qquad
e^2=\frac{\ell\sqrt{\xi}}{2}\Big(\sigma_1-\frac{2j\sin\phi_1\sin\theta}{\sqrt{\xi}\ell^4}dz\Big)\,,\controw
e^{3}&=&\frac{\ell\sqrt{\xi}}{2}\Big(\sigma_2-\frac{2j\cos\phi_1\sin\theta}{\sqrt{\xi}\ell^4}dz\Big)
\,,\quad e^4=-\frac{\ell}{2}\Big(\sigma_3-\frac{2j\cos\theta}{\sqrt{\xi}\ell^4}dz\Big)\,,\quad e^5=\frac{\sqrt{\zeta}\ell}{2}\frac{d\rho}{\rho}\,.
\eea
In this basis the gaugino equation in \eqref{Killing spinor} takes the form
\be
\big(k\Gamma^{23}-\mathrm{i}gq_m\xi\big)\epsilon=0\,.
\ee
Since \((\Gamma^{23})^2=-1\), a nonvanishing Killing spinor
requires \(k^2=g^2q_m^2\xi^2\), or equivalently \(\zeta=\xi^2\).
Thus the near-horizon geometry of the extremal string is in general
non-supersymmetric~\cite{Proust:2025}. For \(k\ne0\), choosing
\(\Gamma^{23}\epsilon=\mathrm{i}\epsilon\) gives \(gq_m\xi=k\),
precisely the condition \eqref{BPS parameter} for the full string.
On this branch the field strengths reduce to
\be
F_{\2,\mathrm{NH}}=\frac{4k}{\xi\ell^2}e^2\wedge e^3\,,\qquad  H_{\3,\mathrm{NH}}=\frac{2q_m}{\xi\ell^3}(e^0\wedge e^1\wedge e^5-e^2\wedge e^3\wedge e^4)\,.
\ee
Since \(H_{\3,\mathrm{NH}}^-=0\) and the dilaton is constant, the
dilatino equation is identically satisfied. Solving the gravitino equation,
we obtain the local Killing spinor
\be
\epsilon_{\mathrm{NH}}=\sqrt{\rho}\epsilon_-+\Big(\frac{1}{\sqrt{\rho}}-\tau\sqrt{\rho}\Gamma^{05}\Big)\epsilon_+\,.\label{Killing spinor NH}
\ee
The constant spinors \(\epsilon_\pm\) satisfy
\be
(\Gamma^7+1)\epsilon_\pm=0\,,\qquad (\Gamma^{23}-\mathrm{i})\epsilon_\pm=0\,,\qquad \Gamma^{01}\epsilon_\pm=\pm \epsilon_\pm\,.
\ee
The last equation labels two independent eigenspaces of
\(\Gamma^{01}\). Chirality then implies
\be
\Gamma^{2345}\epsilon_\pm=\mp\epsilon_\pm\,.
\ee
The \(\epsilon_-\) branch descends from the full string after a local
Lorentz transformation. The \(\epsilon_+\) branch supplies two additional
real supercharges. The local supersymmetry therefore increases from one
quarter to one half, as for the static solution~\cite{Gueven:2003uw}.

For completeness, we comment on the ungauged limit. Setting \(g=0\)
in \eqref{BPS parameter} requires \(k=0\), in which case
\(\xi=\zeta=1\). The gaugino equation is then identically satisfied
and the projection \(\Gamma^{23}\epsilon=\mathrm{i}\epsilon\) drops out.
We thus recover locally \(\mathrm{AdS}_3\times S^3\) with all eight
real supercharges. If instead we set
\(g=0\) in the extremal solution \eqref{NH solution} while keeping
\(k\ne0\), we obtain \(\zeta=\xi=1+2k^2/q_m>1\). The three-sphere
remains squashed and the gaugino equation reduces to
\(\Gamma^{23}\epsilon=0\), which admits no nonzero solution.
Both cases were discussed in Sec.~2 of \cite{Proust:2025}.
Interestingly, the same squashed background preserves supersymmetry
when embedded in the nonchiral \(\mathcal{N}=(1,1)\)
theory~\cite{Eloy:2021Triality,Proust:2025}.

We now return to the gauged theory. To exhibit the local
product structure of \eqref{NH solution}, we introduce the shifted angle
\be
\widetilde\phi_2=\phi_2-\frac{2j}{\sqrt{\xi}\ell^4}z\,,\qquad
 d\widetilde\phi_2=d\phi_2-\frac{2j}{\sqrt{\xi}\ell^4}dz\,.\label{eq:shift}
\ee
The metric is locally \(\mathrm{AdS}_3\times S^3_\xi\) with
\(L_{\mathrm{AdS}_3}=\sqrt{\zeta}\ell\) for all allowed values of
\(g\) and \(k\). On the supersymmetric branch we have
\(L_{\mathrm{AdS}_3}=\xi\ell\). For rotating strings with a round three-sphere, the analogous
local product structure was discussed in
\cite{Cvetic:1998Larsen,Chow:2019Pang}. In our case, a translation
\(z\to z+2\pi R_z\) at fixed \(\phi_2\) induces the shift
\(\widetilde\phi_2\to\widetilde\phi_2-4\pi R_zj/(\sqrt{\xi}\ell^4)\).
Thus the angular momentum enters the identification of the internal
angle. The counting of Killing spinors above is local. A globally
defined Killing spinor must also be compatible with this identification
and the choice of spin structure, as in the BTZ case~\cite{Coussaert:1993}.

We now compute the entropy of the rotating BPS string. The
volume of the squashed three-sphere is
\be
\mathrm{Vol}(S^3_{\xi})=\Omega_3\xi\ell^3\,,
\ee
and dimensional reduction gives
\be
\frac{1}{G_3}=\frac{\Omega_3\xi\ell^3}{G_6}\,.
\ee
The Brown--Henneaux formula~\cite{Brown:1986nw} for the parent
\(\mathrm{AdS}_3\) theory gives
\be
c_L=c_R=\frac{3L_{\mathrm{AdS}_3}}{2G_3}=\frac{3\Omega_3}{2G_6}\xi^2q_eq_m\,.
\ee
With the above identification at fixed \(\phi_2\), we define
the BTZ angle \(\psi\) and the horizon radius \(r_0\) by
\be
z\sim z+2\pi R_z\,,\qquad \psi=\frac{z}{R_z}\,,\qquad r_0=\frac{R_z\sqrt{\Delta}}{\ell^3}\,.
\ee
The circle fibre in the three-dimensional part of \eqref{NH solution} becomes
\be
r_0^2\Big(d\psi-\frac{L_{\mathrm{AdS}_3}}{2r_0}\rho d\tau\Big)^2\,.
\ee
This is the near-horizon geometry of an extremal BTZ black hole, also
known as the self-dual orbifold of \(\mathrm{AdS}_3\)~\cite{Bala:2009}.
With the orientation \(\psi=z/R_z\), the parent BTZ black hole has
\(J_3<0\). To conform with the definitions \eqref{eq:nv}, we label
the vacuum-subtracted levels by \(n_{L,R}=(L_{\mathrm{AdS}_3} M_3\mp J_3)/2\).
Since \(L_{\mathrm{AdS}_3}M_3=-J_3\) at extremality, we obtain
\be
n_R=0\,,\qquad n_L=\frac{r_0^2}{4G_3L_{\mathrm{AdS}_3}}
=\frac{\Omega_3R_z^2}{4G_6}\Big(q_z-\frac{j^2}{q_eq_m}\Big)\,.
\ee
Thus only the sector associated with \(S_L\) contributes.
Rotation reduces the effective momentum by \(j^2/(q_eq_m)\). Applying
the Cardy formula~\cite{Cardy:1986ie,Strominger:1997} gives
\be
S_{\mathrm{Cardy}}=2\pi\Big(\sqrt{\frac{c_L n_L}{6}}+\sqrt{\frac{c_R  n_R}{6}}\Big)=2\pi R_z S_{\mathrm{BPS}}\,.\label{eq:cardy}
\ee
Thus, the entropy per unit coordinate length agrees with
\eqref{thermodynamics BPS}. This comparison uses the semiclassical BTZ
description and assumes the applicability of the Cardy formula.

\subsection{A non-extremal decoupling limit}
\label{sec:decouple}

In taking the limit \eqref{BPS limit}, all three boost parameters
were sent to infinity. It is natural to ask whether one can obtain
a locally \(\mathrm{AdS}_3\) geometry whilst retaining both terms
in \eqref{black hole entropy rewrite}. A clue is provided by
\eqref{eq:natural}. For \(X_1=1\), the two boost factors are
\(\cosh(\delta_1\pm\delta_2)\). Both are of the same order for large
\(\delta_1\) provided we keep \(\delta_2\) finite.

Following the analogous construction for the rotating string with a
round three-sphere~\cite{Cvetic:1998Larsen}, we set \(X_1=1\) and take
\begin{equation}
 \mu=\epsilon^2 m\,,\quad
 (r,a,b)=\epsilon(\rho,\hat a,\hat b)\,,\quad
 (t,z,R_z)=\epsilon^{-1}(\hat t,\hat z,\mathcal R)\,,\quad
 \delta_2=\sigma\,.
 \label{eq:decouple}
\end{equation}
We let \(\epsilon\to0^+\) keeping \(m,\hat a,\hat b,\sigma,\mathcal R,g,k\)
and the following charge parameters fixed,
\begin{equation}
 P=2\mu s_3c_3\,,\qquad q=2\mu s_1c_1\,,\qquad
 \ell^4=Pq\,,\qquad L=\sqrt{\zeta}\ell\,.
 \label{eq:dcharges}
\end{equation}
Thus, only the electric and magnetic boosts become infinite.
The period of \(\hat z\) is \(2\pi\mathcal R\). We scale the original
circle radius in \eqref{eq:decouple} since otherwise the period of
\(\hat z\) would shrink to zero. We take the branch specified in
Sec.~\ref{sec:natural}, with \(2m>(|\hat a|+|\hat b|)^2\).

To see how the metric simplifies, we take
\begin{align}
 t'&=\hat t\cosh\sigma+\hat z\sinh\sigma\,,\qquad
 z'=\hat z\cosh\sigma+\hat t\sinh\sigma\,,\nonumber\\
 f(\rho)&=\frac{(\rho^2+\hat a^2)(\rho^2+\hat b^2)}{\rho^2}-2m
   =\frac{(\rho^2-\rho_+^2)(\rho^2-\rho_-^2)}{\rho^2}\,.
 \label{eq:dboost}
\end{align}
Substituting \eqref{eq:decouple} into \eqref{eq:angularforms} and
\eqref{eq:squares}, we find that \(\Sigma_Q\to q\),
\(\mathcal P(Y)\to q^2\), \(C\to1\), \(\beta\to u\) and
\(N=\epsilon^2q\rho^2+O(\epsilon^4)\). In particular, both one-forms
\(\omega_1\) and \(\omega_2\) become locally exact. They can be
absorbed by shifting the two azimuthal angles,
\begin{align}
 \tilde\phi_1&=\phi_1-\frac{\hat a+\hat b}{\ell^2}(t'-z')\,,&
 \tilde\phi_2&=\phi_2+\frac{\hat a-\hat b}{\sqrt{\xi}\ell^2}(t'+z')\,.
 \label{eq:dshift}
\end{align}
Writing \(\tilde\sigma_3=d\tilde\phi_1+u\,d\tilde\phi_2\), we obtain
\begin{align}
 ds_6^2&=ds_3^2+\frac{\ell^2}{4}\left\{\tilde\sigma_3^2+
 \xi\left[\frac{du^2}{1-u^2}+(1-u^2)d\tilde\phi_2^2\right]\right\},\nonumber\\
 ds_3^2&=-\frac{f(\rho)}{\ell^2}dt'^2+\frac{L^2}{f(\rho)}d\rho^2
   +\frac{\rho^2}{\ell^2}\left(dz'+\frac{\hat a\hat b}{\rho^2}dt'\right)^2 .
 \label{eq:dmetric}
\end{align}
Subtracting \(dt\wedge dz\) from \(B_{\2}\) before taking the limit
and using \(H_{\3}=dB_{\2}+\tfrac12 F_{\2}\wedge A_{\1}\), we find
\begin{align}
 e^\varphi&=\frac{q}{P}\,,\qquad
 A_{\1}=-k\tilde\sigma_3+k(d\tilde\phi_1-d\phi_1)\,,\qquad
 F_{\2}=-k\,du\wedge d\tilde\phi_2\,,\nonumber\\
 H_{\3}&=-\frac{2\rho}{q}\,d\rho\wedge dt'\wedge dz'
       +\frac{P}{4}\,du\wedge d\tilde\phi_1\wedge d\tilde\phi_2\,.
 \label{eq:dflux}
\end{align}
Although the second term in \(A_{\1}\) is locally pure gauge, it can
give rise to a Wilson line. Indeed, under \(\hat z\to\hat z+2\pi\mathcal R\)
at fixed \(\hat t,\phi_1,\phi_2\), we have
\begin{equation}
 (\Delta\tilde\phi_1,\Delta\tilde\phi_2)=
 \frac{2\pi\mathcal R}{\ell^2}
 \left((\hat a+\hat b)e^{-\sigma},
       \frac{\hat a-\hat b}{\sqrt{\xi}}e^\sigma\right).
 \label{eq:dtwist}
\end{equation}
Thus both rotations enter the global identification.

To bring \(ds_3^2\) into the standard BTZ form we must first undo
the boost in \eqref{eq:dboost}, since it is \(\hat z\) that is
periodically identified. Reading off the coefficient of
\(d(\hat z/\mathcal R)^2\) in the three-dimensional metric, we define
\begin{align}
 R^2&=\frac{\mathcal R^2}{\ell^2}\left[
 \rho^2+(\rho_+^2+\rho_-^2)\sinh^2\sigma+
 2\hat a\hat b\sinh\sigma\cosh\sigma\right],\nonumber\\
 t_3&=\frac{L}{\mathcal R}\hat t\,,\qquad
 \psi=\frac{\hat z}{\mathcal R}\,.
 \label{eq:btzcoord}
\end{align}
It follows from \(\rho_+\rho_-=\hat a\hat b\) that
\begin{align}
 ds_3^2&=-N_3^2dt_3^2+\frac{dR^2}{N_3^2}
   +R^2\left(d\psi+\frac{R_+R_-}{LR^2}dt_3\right)^2,\nonumber\\
 N_3^2&=\frac{(R^2-R_+^2)(R^2-R_-^2)}{L^2R^2}\,,\qquad
 R_\pm=\frac{\mathcal R}{\ell}
 (\rho_\pm\cosh\sigma+\rho_\mp\sinh\sigma)\,.
 \label{eq:dbtz}
\end{align}
In particular, the sum and difference of the two BTZ radii are
\begin{equation}
 R_+\pm R_-=\frac{\mathcal R}{\ell}e^{\pm\sigma}
                   \sqrt{2m-(\hat a\mp\hat b)^2}\,.
 \label{eq:rbtz}
\end{equation}
We see that the two square roots occurring in the entropy
\eqref{black hole entropy rewrite} arise directly from the metric.

The squashed sphere has volume \(\Omega_3\xi\ell^3\). Hence
\begin{equation}
 \frac{1}{G_3}=\frac{\Omega_3\xi\ell^3}{G_6}\,,\qquad
 c_L=c_R\equiv c=\frac{3L}{2G_3}
 =\frac{3\Omega_3}{2G_6}\xi\sqrt{\zeta}\,Pq
 =\frac{6\zeta P Q}{R_z}\,.
 \label{eq:dc}
\end{equation}
Here \(Q/R_z\) remains finite in the limit. We have nowhere imposed
the supersymmetry condition \eqref{BPS parameter}. When \(gP\xi=k\)
we have \(\sqrt{\zeta}=\xi\), and the central charge agrees with the
one obtained in the extremal case for the same charge densities.

With our choice of orientation, \(M_3=(R_+^2+R_-^2)/(8G_3L^2)\)
and \(J_3=-R_+R_-/(4G_3L)\). Thus the two levels are fixed by the
geometry,
\begin{equation}
 n_{L,R}=\frac{LM_3\mp J_3}{2}=\frac{(R_+\pm R_-)^2}{16G_3L}\,.
 \label{eq:dlevels}
\end{equation}
Applying the Cardy formula separately to the two sectors gives
\begin{equation}
 2\pi\sqrt{\frac{c\,n_{L,R}}{6}}
 =\frac{\pi(R_+\pm R_-)}{4G_3}
 =\frac{\pi\Omega_3\xi\mathcal R\ell^2}{4G_6}\,
 e^{\pm\sigma}\sqrt{2m-(\hat a\mp\hat b)^2}\,.
 \label{eq:twoCardy}
\end{equation}
On the other hand, in the limit \eqref{eq:decouple} we have
\(\cosh(\delta_1\pm\delta_2)\sim\epsilon^{-1}
\sqrt{q/(2m)}\,e^{\pm\sigma}\). Substituting this into
\eqref{eq:natural} and multiplying by \(2\pi R_z\), we obtain
precisely \eqref{eq:twoCardy} for \(\mathcal S_L\) and \(\mathcal S_R\).
Taking the sum and difference gives \(2\pi R_z S_\pm\to\pi R_\pm/(2G_3)\)
for the two horizons.\par

We can also express the BTZ charges in terms of the excitation energy,
momentum and angular momenta of the string. Taking the same limit of \eqref{eq:thermo} and
\eqref{Mass alpha} with \(\alpha=0\), we find
\begin{equation}
 \frac{LM_3\mp J_3}{2}
 =\lim_{\epsilon\to0}\left[
 \frac{R_z}{2}(\mathcal M-Q\pm p)-\frac{6\zeta}{c}\,j_{L,R}^2
 \right]\,,
\label{eq:btz-charge-limit}
\end{equation}
where we have used the notation of \eqref{eq:totals} and
\eqref{eq:entropycharge}. The quadratic terms reflect the change of
frame in \eqref{eq:dshift}. In the original six-dimensional coordinates,
the two BTZ Killing vectors are
\begin{align}
 \partial_{t_3}
 &=\frac{R_z}{L}\,\partial_t
 +\frac{\mathcal R}{L\ell^2}\left[
  (\hat a+\hat b)e^{-\sigma}\partial_{\phi_1}
 -\frac{\hat a-\hat b}{\sqrt{\xi}}e^{\sigma}\partial_{\phi_2}\right],
\label{eq:btz-time-generator}\\
 \partial_\psi
 &=R_z\,\partial_z
 -\frac{\mathcal R}{\ell^2}\left[
  (\hat a+\hat b)e^{-\sigma}\partial_{\phi_1}
 +\frac{\hat a-\hat b}{\sqrt{\xi}}e^{\sigma}\partial_{\phi_2}\right].
\label{eq:btz-angle-generator}
\end{align}

As a further check, the dimensionless temperatures of the two sectors
are
\begin{equation}
 \mathcal T_{L,R}=\frac{R_+\pm R_-}{2\pi L}
 =\lim_{\epsilon\to0}\frac{\mathcal R}{2\epsilon\beta_{L,R}}\,,\qquad
 \lim_{\epsilon\to0}\mathcal S_{L,R}
 =\frac{\pi^2c}{3}\mathcal T_{L,R}\,.
 \label{eq:dtemp}
\end{equation}
The factor of two follows from using chiral energies
\((\mathcal M\pm p)/2\) at fixed charges and the factor of
\(\epsilon\) from the rescaling of time in \eqref{eq:decouple}.
Both temperatures are nonzero for the non-extremal solutions under
consideration. The agreement of the two classical entropy formulae
holds throughout this limit. A microscopic interpretation assumes
that the dual theory is in the regime of validity of the Cardy
formula~\cite{Hartman:2014}.

\subsection{The entropy away from the decoupling limit}
\label{sec:finite}

It is of interest to see to what extent the above result persists
for the full solution \eqref{black hole 3 charges}. We continue to
take \(X_1=1\) and use the mass in \eqref{Mass alpha} with \(\alpha=0\).
Let \(E=\mathcal M-Q\). Keeping \(c\) in \eqref{eq:dc} fixed at
the value determined by the charge densities, we can rewrite
\eqref{eq:entropycharge} as
\begin{align}
 \mathcal S_{L,R}&=2\pi\sqrt{\frac{c}{6}\,n^{\rm eff}_{L,R}}\,,\nonumber\\
 n^{\rm eff}_{L,R}
 &=\frac{R_z}{2}(E\pm p)+\frac{R_z}{4Q}(E^2-p^2)
   -\frac{6\zeta}{c}j_{L,R}^2\,.
 \label{eq:efflevels}
\end{align}
The second term is common to both sectors and hence drops out of the
level difference. In the limit \eqref{eq:decouple}, \(E,p=O(\epsilon)\)
and \(Q=O(\epsilon^{-1})\), so that this term is \(O(\epsilon^2)\).
It also vanishes on the chiral branch \(E=p\).
Defining
\begin{equation}
 E_0=E+\frac{E^2-p^2}{2Q}\,,\qquad
 E=\sqrt{Q^2+2QE_0+p^2}-Q\,,
 \label{eq:flow}
\end{equation}
we see that the spin-independent parts of the two levels in
\eqref{eq:efflevels} are simply \(R_z(E_0\pm p)/2\).
Interestingly, \eqref{eq:flow} has the same functional form as the
finite-volume spectrum of \(T\bar T\)-deformed
theories~\cite{Smirnov:2016TT,Cavaglia:2016TT}. For a related result
in the NS5--F1 system see \cite{Apolo:2019TsT} and Appendix~B of
\cite{Chakraborty:2020TT}.
Here \eqref{eq:efflevels} follows algebraically from the entropy.
To establish such an interpretation one would need an independent
derivation of the energy relation and of the two spin-dependent
shifts, taking into account the identifications \eqref{eq:dtwist}.

\section{Conclusion}\label{Conclusion}

In this paper we have generalized the rotating dyonic string solution
of \cite{Ma:2023rdq} to the case of two independent angular momenta.
An interesting feature of the magnetic seed solution is that \(A_t\)
is proportional to \(k(a-b)\). Thus the Maxwell field acquires an
electric component even before we turn on the electric string charge.
For a noncompact string the exterior is stably causal for any
value of the rescaling parameter \(X_1>0\). For a periodic string it
suffices to require \(X_1^2|\tanh\delta_2|<1\). One may ask whether
the first law fixes \(X_1\). We found that at fixed magnetic and
dipole charges, the only term in \(\Theta\) that need not be an
exact variation is \(-2\mu\,\delta\log X_1\). Thus the first law
allows \(X_1\) to be an arbitrary function of \(\mu\).

The combinations \(J_a-J_b\) and \(J_a+J_b\) enter the first
laws for \(S_L=(S_++S_-)/2\) and \(S_R=(S_+-S_-)/2\), respectively,
on the branch specified in Sec.~\ref{sec:natural}.
We found that the product of the two
horizon entropies, \(S_+S_-=S_L^2-S_R^2\), is independent of the
mass and of \(X_1\). In the supersymmetric limit considered
here both \(J_a+J_b\) and \(S_R\) vanish. The rotation imposes
no further projection on the Killing spinor and the supersymmetry
is enhanced locally from one quarter to one half at the horizon.

A different limit is obtained by keeping the momentum boost
finite and scaling the radius of the string circle. We found that the
near-horizon geometry is then locally the direct product of a
non-extremal BTZ black hole and a squashed three-sphere. Although
the rotations can be removed locally from the metric on the
three-sphere, they enter the identifications of both azimuthal
angles. The sum and difference of the BTZ horizon radii are
determined by the original string parameters as in \eqref{eq:rbtz}.
Consequently the Cardy formula accounts separately for \(S_L\)
and \(S_R\) in this limit.

For \(X_1=1\) the full entropy also admits the simple expression
\eqref{eq:efflevels}. The same quadratic correction to the energy
occurs in both sectors. It would be interesting to see whether the
relation \eqref{eq:flow} can be understood in terms of a
\(T\bar T\) deformation of the theory describing the decoupled
string.

A further question is whether the rotating string admits a
deformation to a solution of an anomaly-free extension of the
Salam-Sezgin model. Since
\(e^{-\varphi}=q_m/(r^2+q_e)\) for the BPS string, the relative
correction to the gauge kinetic function is largest at the horizon.
Taking \(\lvert\tilde v/v\rvert q_m/q_e\ll1\) keeps this correction
small throughout the exterior. It remains to examine the equations
of the additional fields and the higher derivative corrections in
this regime.

\section*{Acknowledgements}

L.M.~is supported in part by National Natural Science Foundation of China (NSFC) grant No.~12447138, Postdoctoral Fellowship Program of CPSF grants No.~GZC20241211, No.~YJC20261153 and No.~2024M762338, and also by the Tianjin University Self-Innovation Fund New Inspiration Fund No.~2026XQM09934. Y.P.~is supported in part by the NSFC grant No.~12575076 and No.~12647102. H.L.~is supported in part by the NSFC grants No.~12375052. We acknowledge the use of AI programs during the exploratory and editorial stages of this work. All technical results were independently verified by the authors.

\end{document}